\documentclass[%
 reprint,
 amsmath,amssymb,
 aps,prb
]{revtex4-1}
\usepackage{graphicx}
\usepackage{dcolumn}
\usepackage{bm}

\usepackage{braket}
\usepackage{xcolor}
\begin{document}
\title{Bulk Photovoltaic Effect in Magnetized Rashba-Dresselhaus Systems}
\author{Debabrata Sinha}
\affiliation{Department of Physics, Ramakrishna Mission Vidyamandira, Belur Math, Howrah 711 202, India}

\date{\today}

\begin{abstract}
Breaking inversion and time-reversal symmetries simultaneously in two-dimensional spin-orbit-coupled electron gases under a magnetic field unlocks nonreciprocal second-order bulk photovoltaic responses. Here, we derive exact closed-form expressions for both the injection and shift conductivities across pure Rashba, Dresselhaus, and persistent spin helix (PSH) regimes, uncovering a frequency-induced sign reversal of the photocurrent at finite chemical potential $\mu$. Driven by the geometric interplay between parabolic kinetic dispersion and Zeeman-shifted spin-orbit bands, Pauli blocking restricts resonant transitions to asymmetric momentum-space arcs whose net velocity asymmetry inverts above a critical chemical potential exceeds the shifted Dirac-point energy $E_0$. In the pure Rashba and Dresselhaus limit, the sign-reversal frequency obeys an exact isotropic scaling $\omega_c \propto \sqrt{\mu-E_0}$, that vanishes continuously at the Lifshitz transition $\mu=E_0$, whereas at the PSH point ($\alpha=\beta$), parallel line geometry transform $\omega_c$ into a field-angle dependent threshold bounded by the anticrossing gap. Crucially, coplanar spin-momentum locking enforces a complete polarization-selective separation across the entire Rashba-Dresselhaus parameter space. Linearly polarized light probes a background-free magnetic injection current ($\mathrm{Re}\!\left[\sigma^{c;ab}_{\mathrm{shift}}(\omega)\right] = 0$), while circularly polarized light isolates a pure, scattering-independent circular shift current ($\mathrm{Im}\!\left[\sigma^{c;xy}_{\mathrm{shift}}(\omega)\right] = 0$). Tuning to equal Rashba and Dresselhaus couplings (PSH regime) extinguishes all circular photocurrents and transforms the in-plane magneto-photocurrent anisotropy from twofold to fourfold. These findings establish an all-optical mechanism for reversing dc photocurrents and diagnosing Fermi-surface Lifshitz transitions in semiconductor quantum wells and oxide interfaces.
\end{abstract}
\maketitle

\textit{\color{blue}Introduction:} The bulk photovoltaic effect (BPVE) generates a steady dc photocurrent in uniform, noncentrosymmetric crystals under uniform homogeneous illumination without requiring $p$-$n$ junction or external bias~\cite{Dai-CPR23,Aversa-PRB95,Sipe-PRB00}. As a second order nonlinear optical response, the BPVE comprises two primary mechanisms: injection current and shift current~\cite{Zhang-Natcom19,Jiang-RPP25} which are governed by the quantum metric and Berry curvature, and shift vector~\cite{Holder-PRR20, Ahn-PRX20,Ezawa-PRB25,Ahn-Nat22}. When both inversion ($\mathcal{P}$) and time reversal ($\mathcal{T}$) symmetries are broken, such as in spin-orbit coupled two-dimensional electron gaes (2DEGs) subjected to a magnetic field, nonreciprocal magnetic injection and shift currents emerge\cite{Watanabe-PRX21, Mao-arXiv26}. 

Despite rapid progress\cite{Ezawa1-PRB25, Lin-PRB26,Sivianes-PRB23,Kaneko-PRL21}, harnessing magnetic BPEV responses in low-dimensional spin-orbit systems faces two key challenges. First, experimentally disentangling individual nonlinear mechanisms-such as linear magnetic injection, circular photogalvnic injection, and shift currents are notoriously difficult because multiple tensor components coexist and interfere under generic light polarization and magnetic-field orientations\cite{Jiang-Rep2025}. Second, reversing the polarity of a bulk dc photocurrent conventionally requires invasive or slow external interventions, such as flipping the applied magnetic field, switching optical helicity, or sweeping an electrostatic gate across a band inversion point. Identifying a symmetry-protected platform that isolates pure, background-free photocurrent channels while enabling all-optical switching remains an open goal.

In this Letter, we address both challenges by deriving exact closed-form expressions for the full injection and shift conductivity tensors in 2DEGs across pure Rashba, Dresselhaus, and persistent spin helix (PSH) regimes under in-plane and out-of-plane Zeeman fields. We uncover a universal, purely frequency-induced sign reversal of the photocurrent at finite chemical potential $\mu$; driven by asymmetric Pauli blocking across Zeeman shifted spin-orbit bands. At crtical frequency $\omega=\omega_c$, the net dc current flip sign without altering the magnetic field, light polarization, or gate voltage. In the pure Rashba limit under an in-plane magnetic field, linear shift and circular injection current vanish identically, isolating a pure magnetic injection response alongside a pure circular shift current that flips sign at $\omega_c \propto \sqrt{\mu-E_0}$. Remarkably, tuning to equal Rashba and Dresselhaus coupling ($\alpha=\beta$, the PSH regime) extinguishes all circular photocurrent even in the presence of an out-of-plane Zeeman field and locks all eight in-plane injection components to be identical.

\textit{\color{blue}Injection and Shift Conductivities:} In a two-dimensional Rashba/Dresselhaus system under an in plane and out of plane magnetic field ($M_x,M_y,M_z$), both inversion symmetry ($\mathcal{P}$, broken by SOC) and time-reversal symmetry ($\mathcal{T}$, broken by $\vec{M}$) are simultaneously broken. This unlock non reciprocal second-order bulk photovoltaic responses. The second-order optical response under uniform illumination of light has the form $j^c(\omega_1+\omega_2)=\sigma^{c;ab}(\omega_1+\omega_2;\omega_1,\omega_2)E_a(\omega_1)E_b(\omega_2)$. For dc generation
\begin{eqnarray}
j^c_{dc}=\sigma^{c;ab}_{dc}E_a(\omega)E_b(-\omega)
\end{eqnarray}
In the clean limit, the interband transition are described by two process; injection and shift\cite{Sipe-PRB00,Ahn-PRX20,Juan-PRR20},
\begin{eqnarray}
\sigma^{c;ab}_{dc}=\sigma^{c;ab}_{inj}+\sigma^{c;ab}_{shift}
\end{eqnarray}
 The injection and shift current conductivities are given by,
\begin{eqnarray}
\sigma^{c;a,b}_{inj}&=&-\frac{2\pi e^3\tau}{\hbar^2}\int_{\vec{k}}\sum_{n\neq m}f^{FD}_{nm}\Delta^c_{mn}r^b_{nm}r^a_{mn}\nonumber\\&&\times\delta(\omega_{mn}-\omega)\\
\sigma^{c;ab}_{shift}&=&-\frac{\pi e^3}{\hbar^2}\int_k\sum_{nm}f^{FD}_{nm}(R^{c,a}_{mn}-R^{c,b}_{nm})r^{b}_{nm}r^a_{mn}\nonumber\\&& \times\delta(\omega_{mn}-\omega)
\end{eqnarray}
where $\int_{\vec{k}}=\int d^2k/(2\pi)^2$, $f^{FD}_n$ is the Fermi-Dirac distribution of the band $n$, $f^{FD}_{nm}=(f^{FD}_n-f^{FD}_m)$, $\hbar \omega_{mn}=\hbar \omega_m-\hbar\omega_n$ is the energy difference between bands $m$ and $n$, $H\ket{n}=\hbar \omega_n\ket{n}$, $r^a_{mn}=\bra{m}i\partial_a\ket{n}$, $v^c_{mn}=\hbar^{-1}\bra{m}\partial_cH\ket{n}$. The shift vector $R^{c;a}_{mn}=r^c_{mm}-r^c_{nn}+i\partial_clog r^a_{mn}$ is called shift vector, characterizing the interband transition of the displacement and $\Delta^c_{mn}=v^c_{mm}-v^c_{nn}$ is the interband transition of the velocity.

Let the incident light propagate along $+z$-direction. The electric field for the linearly polarized light take the form $\vec{E}^{\updownarrow}(t)=|E|e^{-i\omega t}(\cos \phi,\sin \phi,0)+c.c.$ and circularly polarized light $\vec{E}^\circlearrowleft(t)=|E|e^{-i\omega t}(1,i,0)+c.c.$ and $\vec{E}^\circlearrowright(t)=|E|e^{-i\omega t}(1,-i,0)+c.c.$. The conductivities are given by\cite{Ahn-PRX20,Jiang-Rep2025}
\begin{eqnarray}
\sigma^{c;\updownarrow}&=&Re \sigma^{c;xx}\cos^2\phi+Re \sigma^{c;yy}\sin^2\phi\nonumber\\&&+2Re \sigma^{c;xy}\cos\phi \sin\phi\\
\sigma^{c;\circlearrowleft}&=&Re \sigma^{c;xx}+Re \sigma^{c;yy}+2Im \sigma^{c;xy}\nonumber\\
\sigma^{c;\circlearrowright}&=&Re \sigma^{c;xx}+Re \sigma^{c;yy}-2Im \sigma^{c;xy}\nonumber\\
\end{eqnarray}

\begin{figure}
\includegraphics[scale=.38]{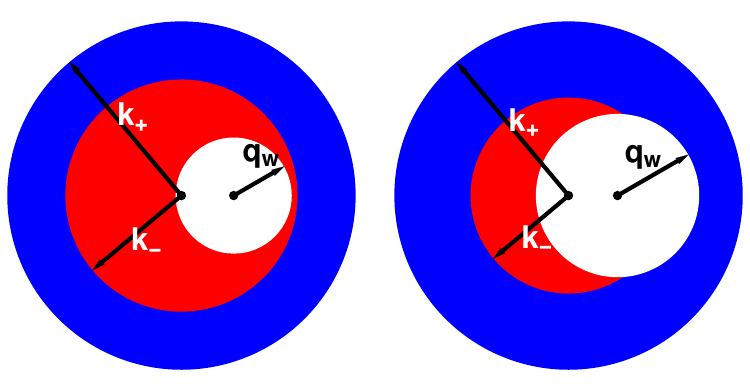}
\includegraphics[scale=.38]{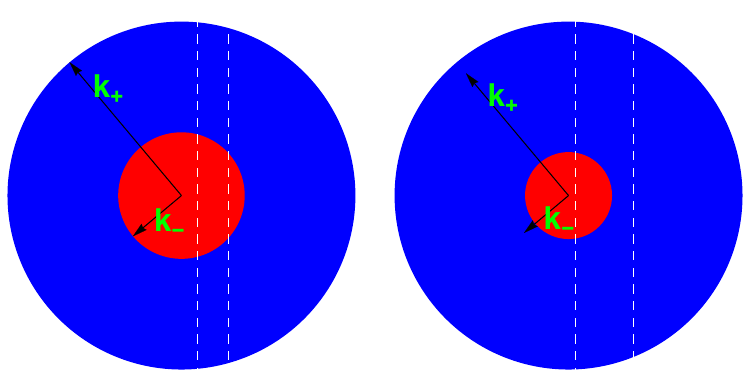}
\caption{Momentum-space geometry of Pauli-blocked interband transitions. Upper panels: Pure Rshba limit, showing the concentric Pauli-blocking circles of radii $k_+$ and $k_-$ centered at the origin alongside the optical resonance circle of radius $q_\omega$ centered at the shifted Dirac point $k_0$. At the optical threshold $\omega=\omega_{\mathrm{min}}$ (upper left), the inner Pauli circle $k_-$ touches the farthest edge of the resonance circle ($k_{\mathrm{far}}=k_0+q_\omega$). At the critical frequency $\omega=\omega_c$ (upper right), the active resonance arcs to the left and right of $k_0$ possess equal and opposite group-velocity asymmetries, yielding a net zero photocurrent and triggering the sign reversal. Lower panels: PSH limit, where the optical resonance condition reducs to two parallel lines (white dotted line) slicing the $k_\pm$ annulus; the injection conductivity reverses sign when the Pauli-blocked chord lengths balance ($\mathcal{L}_+=\mathcal{L}_-$) as the resonant lines sweep across the inner boundary $k_-$.}
\label{reso-circle}
\end{figure}

\textit{\color{blue}Linear Injection Conductivity}: The Hamiltonian for Rashba coupled system in presence of in-plane magnetic field given by
\begin{eqnarray}
H=\frac{\hbar^2k^2}{2m}+\alpha(k_y\sigma_x-k_x\sigma_y)+\vec{M}\cdot\vec{\sigma}
\end{eqnarray}
We define
\begin{eqnarray}
q_x=k_x-\frac{M_y}{\alpha}\qquad q_y=k_y+\frac{M_x}{\alpha}
\end{eqnarray}
The in-plane magnetic field titled the spectrum and shifted the Dirac cone at $\vec{k}_0=(\frac{M_y}{\alpha},-\frac{M_x}{\alpha})$.
The energy eigenvalues are
\begin{eqnarray}
E_\pm=E_0+\frac{\hbar^2 q^2}{2m}+\frac{2}{\alpha}(q_xM_y-q_yM_x)\pm \alpha |q|
\end{eqnarray}
where $E_0=\frac{\hbar^2k^2_0}{2m}$ and $|q|=\sqrt{q^2_x+q^2_y}$. The optical resonance condition is determined by the energy separation between the two bands,
\begin{eqnarray}
\Delta E=E_+-E_-=2\alpha |q|=\hbar \omega 
\label{reso-cond}
\end{eqnarray}
where $\omega$ is the frequency of the incident radiation. This condition defines a resonant circle of radius $q_\omega=\frac{\hbar \omega}{2\alpha}$ centered at the Dirac point $\vec{k}_0$ in momentum space.  At zero temperature, the Pauli blocking factor $f_{-+}=\Theta(\mu-E_-)\Theta(E_+-\mu)$ restricts the allowed optical transition to the annular region $k^2_-<k^2<k^2_+$, where $k_\pm=\sqrt{\frac{2m}{\hbar^2}(\mu\pm \frac{\hbar \omega}{2})}$. The two boundaries of this annulus correspond to the constant-energy contours of lower and upped bands, respectively. The closed form expression of longitudinal and transverse conductivites are
\begin{align}
\sigma^{x;xx}_{\mathrm{inj}}(\omega) &= \sigma_0(\omega) \sin\phi_M \Big[\cos^2\phi_M I_2 \nonumber \\
&\quad + (\sin^2\phi_M - 2\cos^2\phi_M)I_1\Big], \nonumber \\
\sigma^{x;yy}_{\mathrm{inj}}(\omega) &= \sigma_0(\omega) \sin\phi_M \big(\sin^2\phi_M I_2\nonumber\\&\quad + 3\cos^2\phi_M I_1\big).
\label{inj-cond-exp}
\end{align}
similarly, for other components $\sigma^{y;yy}_\mathrm{inj}$ and $\sigma^{y;xx}_\mathrm{inj}$. Here
\begin{eqnarray}
I_1&=&\frac{1}{3}(s^3_+-s^3_-)\\
I_2&=&(s_+-s_-)-\frac{1}{3}(s^3_+-s^3_-)
\end{eqnarray}
with $s_+=\sin\theta_\mathrm{max}$, $s_-=\sin\theta_\mathrm{min}$ and $\theta_{\mathrm{max/min}}=\arccos [(k^2_0+q^2_\omega-k^2_\pm)/2k_0q_\omega]$.
We first consider $\mu>E_0$. In the limit $\omega \to 0$, the inner and outer Pauli-blocking radii approach the bare Fermi radius $k_{\pm}\to k_F=\sqrt{\frac{2m\mu}{\hbar^2}}$. Consequently, for sufficiently small $\omega$, the resonant circle centered at $\vec{k}_0$ lies entirely inside the Pauli-blocking circle of radius $k_-$. In this situation both bands $E_-$ and $E_+$ are below $\mu$, and the optical transition are therefore forbidden. As the incident frequency increases, the radius of the resonant circle grows, while the inner Pauli-blocking radius decreases. The onset of optically allowed transitions occurs when the resonant circle touches the inner Pauli-blocking boundary. This condition is reached when the farthest point of the resonane circle from the origin lies on the inner Pauli-blocking circle (see Fig.(\ref{reso-circle})). Thus the thresold condition is 
\begin{eqnarray}
k_0+q_\omega=k_-=\sqrt{\frac{2m}{\hbar^2}(\mu-\frac{\hbar \omega}{2})}
\label{cond1}
\end{eqnarray}
The above condition lead to the threshold frequency at $\hbar \omega_m \approx 2\alpha (k_F-k_0)$. For frequency above the threshold a finite portion of the resonant circle enters the Pauli-allowed annular region, thereby permitting interband optical transition.

We now consider the case in which $\mu <E_0$ i.e. $k_F<k_0$ (including $\mu \leq 0$, where $k_F=0$). In the limit $\omega \to 0$, the resonance circle around $k_0$ sits outside the outer circle $k_+$. In this regime both bands $E_-$ and $E_+$ are above $\mu$ and interband optical transitions are forbidden by Pauli blocking. As the incident frequency increases, the resonant circle expands while the outer Pauli-blocking radius $k_+$ also increases. The onset of optically allowed transition occurs when the nearest point of the resonant circle(i.e. $k_0-q_\omega$) touches the outer Pauli-blocking boundary. The corresponding threshold condition is
\begin{eqnarray}
k_0-q_\omega=k_+=\sqrt{\frac{2m}{\hbar^2}(\mu+\frac{\hbar \omega}{2})}
\label{cond2}
\end{eqnarray}
For frequencies above this threshold, a portion of the resonant circle enters the Pauli-allowed annular region, allowing interband optical transition. 
\begin{figure}
\includegraphics[scale=.3]{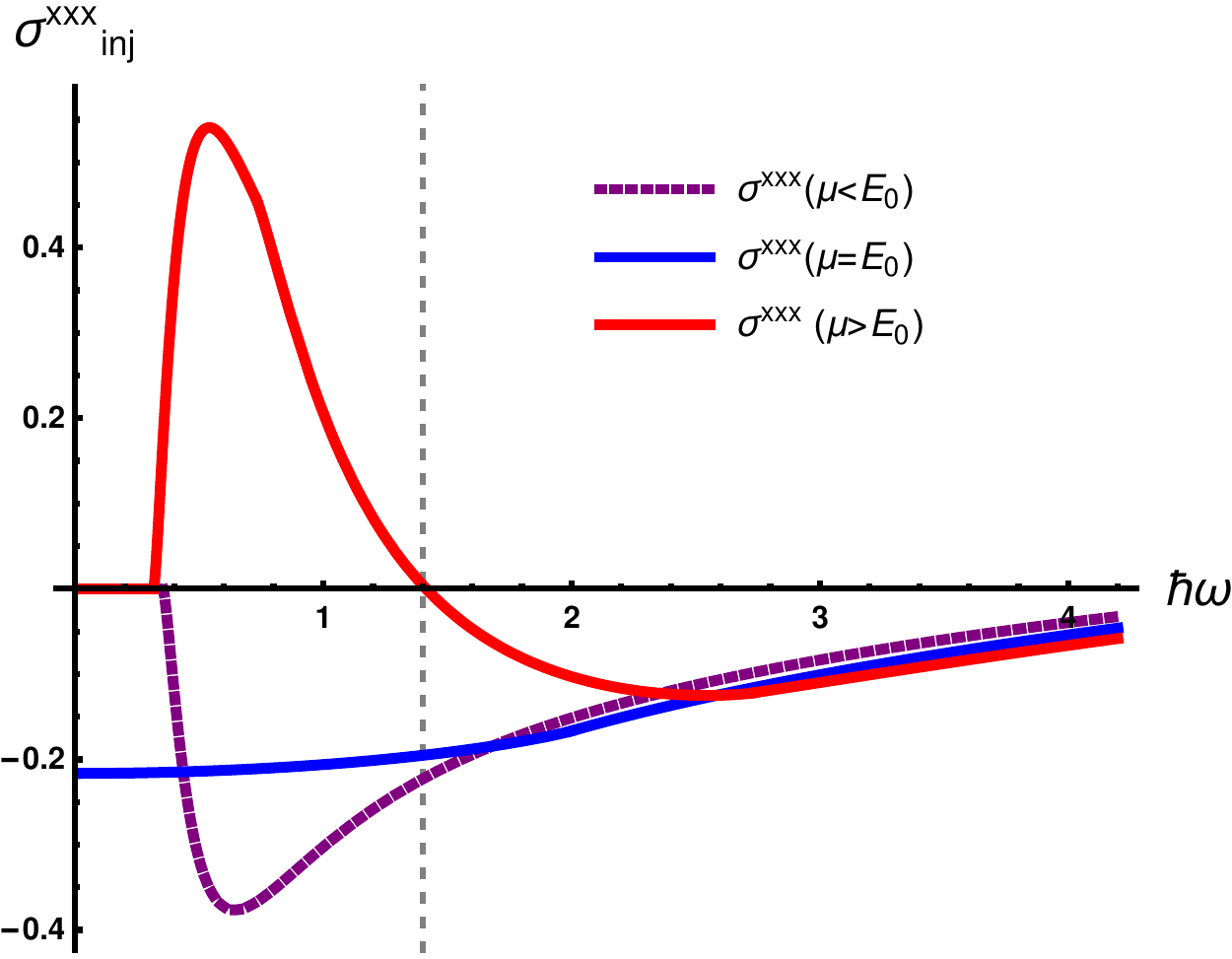}
\caption{Plot of $\sigma^{x;xx}_{inj}$ with photon energy $\hbar \omega$ for three different condition $\mu>E_0$, $\mu=E_0$ and $\mu<E_0$. The other parameters are $\alpha=1$, $M=1$, $\phi_M=\pi/2$. The conductivity changes sign at the frequency, shown in dotted vertical line.}
\label{sign-rev}
\end{figure}
Finally, when the chemical potential coincides with the energy of the shifted Dirac point i.e., $\mu=E_0$ (where $k_F=k_0$). The Fermi surface touches the shifted Dirac point $k_0$ directly, allowing gapless interband transition down to zero photon frequency. At $\mu=E_0$, the relative geometry of the Fermi surface and the shifted Dirac point changes. We refer to this critical condition as the Lifshitz point. It separates the two finite frequency-threshold regime $\mu>E_0$ and $\mu<E_0$, discussed above. 

\begin{figure}
\includegraphics[scale=.3]{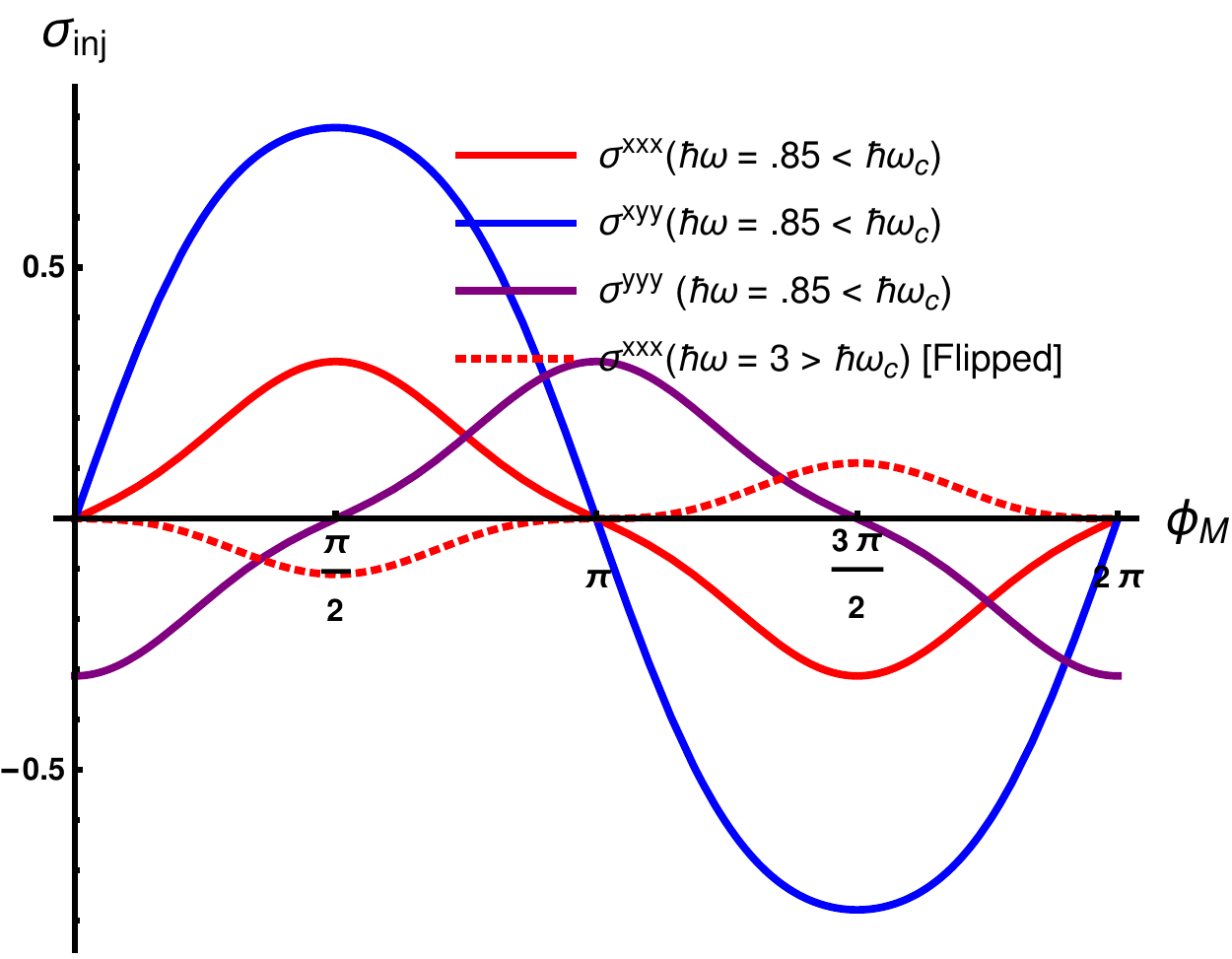}
\caption{Plot of $\sigma^{a;bc}_{inj}$ with magnetization angle $\phi_M$. The other parameters are $\mu=1.5 \epsilon_0$, $\alpha=1.0\epsilon_0/k_0$, $M_0=0.8 \epsilon_0$.}
\label{inj_cond_angle}
\end{figure}

The conductivity changes sign when the active optical transition arc crosses the vertical axis passing through the shifted Dirac point $\vec{k}_0$, which occurs at the exact critical frequency
\begin{eqnarray}
\hbar \omega_c=2\alpha\sqrt{\frac{2m(\mu-E_0)}{\hbar^2}}
\label{cond3}
\end{eqnarray}
From Eq.~(\ref{inj-cond-exp}), $\sigma^{x;xx}_{\mathrm{inj}} \propto \frac{1}{\omega}(s^3_+-s^3_-)$, the injection conductivity vanishes and changes sign when $s_+=s_-$ ($0<s_\pm<1$), requiring $\cos \theta_+=-\cos \theta_-$. Substituting $\cos \theta_\pm=\frac{k^2_0+q^2_\omega-k^2_\pm}{2k_0q_\omega}$, yields the critical frequency condition in Eq.(\ref{cond3}). A real solution ($\omega_c$) exists if and only if $\mu>E_0$, meaning the bare Fermi circle ($k_F$) encloses the momentum shift $k_0$). In addition, the inner Pauli circle must exist and intersect the resonance circle at $\omega_c$, which requires $k^2_-=k^2_F-\frac{m\omega_c}{\hbar}$ ($\mu>\frac{\hbar \omega_c}{2}$). For $k^2_-\le 0$, the inner boundary is clamps at $\cos \theta_-=1$ ($s_-=0$), preventing $s_+=s_-$ within the active window. For $\mu<E_0$, Eq.(\ref{cond3}) has no real root, and $\sigma_{\mathrm{inj}}(\omega)$ retains a single sign throughout active bandwidth. At $\omega=\omega_c$, $\cos \theta_\pm(\omega_c)=\mp\frac{m\omega_c}{2\hbar k_0q_{\omega_c}}=\mp\frac{k_R}{k_0}$, where $k_R=\frac{m\alpha}{\hbar^2}$. Therefore, a clean sign flip inside the active optical bandwidth requires $k_0>k_R$, meaning the Zeeman splitting exceeds the spin-splitting energy scale ($M_0> \frac{m \alpha^2}{\hbar^2}$). Fig.~(\ref{sign-rev}) shows the longitudinal injection conductivity as a function of frequency $\omega$ across different chemical potential $\mu$. While the interband optical transition threshold for $\mu \gtrless E_0$ are governed by Eq.~(\ref{cond1},\ref{cond2}), the threshold vanishes ($\omega=0$) at $\mu=E_0$. Fig.~(\ref{inj_cond_angle}) shows the variation of longitudinal and transverse injection conductivity with magnetization angle $\phi_M$.

\begin{figure}
\includegraphics[scale=.28]{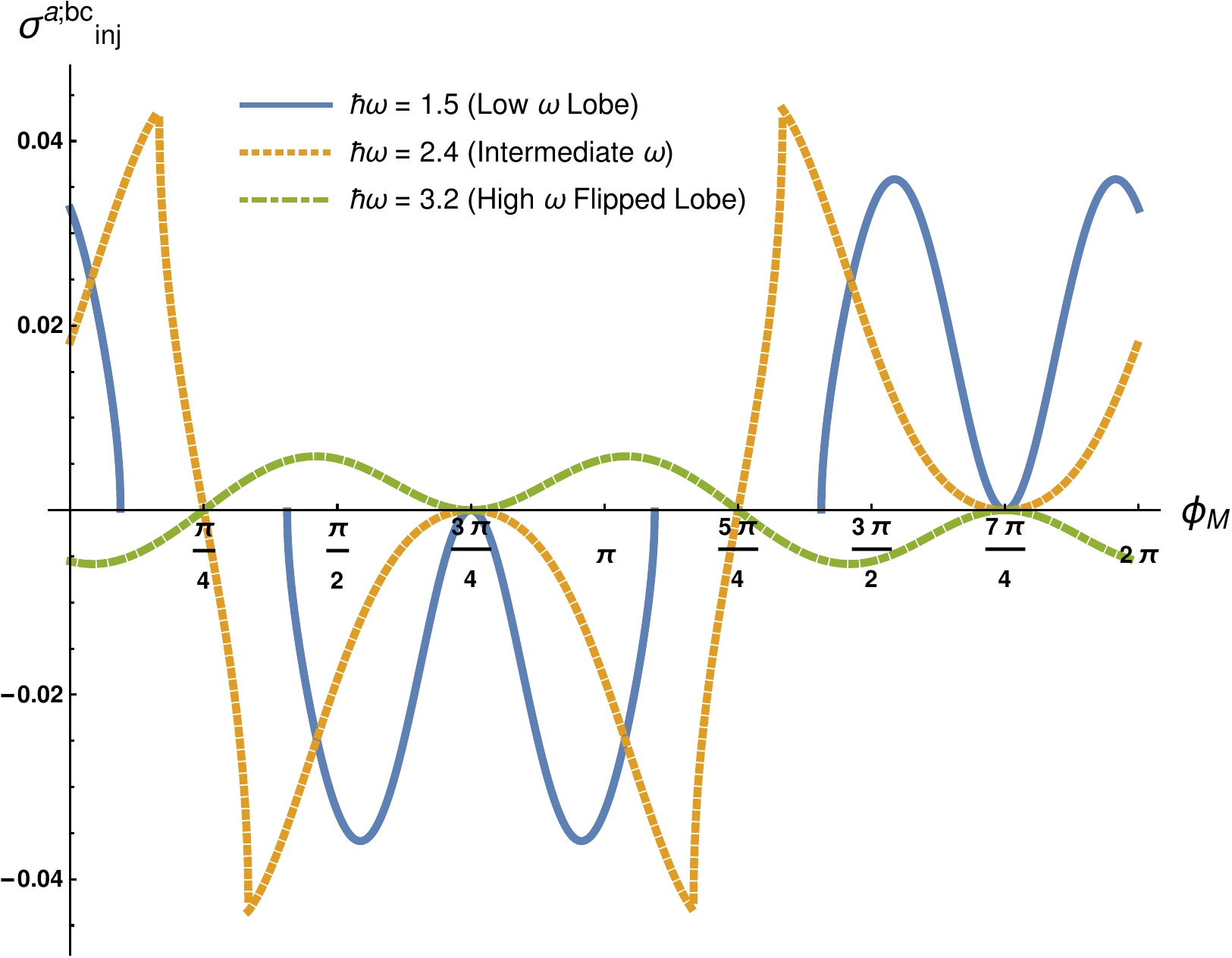}
\caption{Plot of $\sigma^{a;,bc}_{inj}$ with magnetization angle $\phi_M$. The conductivity is expressed in unit of $\sigma_0=\frac{e^3\tau}{\pi \hbar^2 k_0}$.  Here $\lambda=1.0 \epsilon_0/k_0$, $\mu=1.5\epsilon_0$ and $M_0=.85 \epsilon_0$.}
\label{angle_plot}
\end{figure}

We now consider the case of equal Rashba and Dresselhaus coupling ($\alpha=\beta=\lambda$). In the presence of an in-plane magnetic field, the system is described by the Hamiltonian,
\begin{eqnarray}
H&=&\frac{\hbar^2 k^2}{2m}+\lambda(k_x+k_y)(\sigma_x-\sigma_y)\nonumber\\&&+M_x\sigma_x+M_y\sigma_y
\label{eq-coup}
\end{eqnarray}
In the rotated coordinate system $\{\hat{e}_\perp, \hat{e}_\parallel\}$ where $\hat{e}_\perp=(\hat{x}+\hat{y})/\sqrt{2}$ and $\hat{e}_\parallel=(\hat{x}-\hat{y})/\sqrt{2}$, the Hamiltonian in Eq.~(\ref{eq-coup}) simplifies to
\begin{eqnarray}
H=\frac{\hbar^2(q^2_1+q^2_2)}{2m}+2\lambda(q_1-q_0)\sigma_\parallel+M_\perp \sigma_\perp
\label{eq-simp}
\end{eqnarray}
where $q_{1(2)}=(k_x+(-)k_y)/\sqrt{2}$, $M_\parallel=(M_x-M_y)/\sqrt{2}$ and $M_\perp=(M_x+M_y)/\sqrt{2}$. Here, the parallel Zeeman componentshifts the  anticrossing lines to $q_1=q_0 \equiv -\frac{M_\parallel}{2\lambda}$, while the transverse component $M_\perp$ lifts the degeneracy along this line. Diagonalizing Eq.~(\ref{eq-simp}) yields the enegry dispersion
\begin{eqnarray}
E_\pm(q)=\frac{\hbar^2(q^2_1+q^2_2)}{2m}\pm d(q_1)
\end{eqnarray}
with $d(q_1)=\sqrt{4\lambda^2(q_1-q_0)^2+M^2_\perp}$, corresponding to a minimum direct gap of $2|M_\perp|$ along the anticrossing line. Because $\Delta v^x_{+-}=\Delta v^y_{+-}$ and $r^x_{+-}=r^y_{+-}$, all eight in plane tensor components of the injection conductivity tensor $\sigma^{a;bc}_{\mathrm{inj}}$ are identical. The optical resonance condiction $2d(q_1)=\hbar \omega$ selects two parallel lines in momentum space at
\begin{eqnarray}
q^\pm_1=q_0 \pm \Delta q_\omega
\end{eqnarray}
where $\Delta q_\omega=\frac{1}{2\lambda}\sqrt{(\frac{\hbar \omega}{2})^2-M^2_\perp}$. For $\hbar \omega >2|M_\perp|$, integrating over the resonant condition occurs at $T=0$ yields the exact analytical injection conductivity
\begin{eqnarray}
\sigma^{a;bc}_{\mathrm{inj}}=-\frac{4\sqrt{2}e^3\tau\lambda^2 M^2_\perp}{\pi\hbar^6\omega^4}(\mathcal{L}_+-\mathcal{L}_-)
\end{eqnarray}
where $2 \mathcal{L}_\pm$ denotes the Pauli-blocking segment length along each resonant line $q_1=q^\pm_1$, given by
\begin{align}
\mathcal{L}_\pm &= \sqrt{k_+^2 - (q_1^\pm)^2}\,\Theta\!\left(k_+^2 - (q_1^\pm)^2\right) \nonumber\\
&\quad - \sqrt{k_-^2 - (q_1^\pm)^2}\,\Theta\!\left(k_-^2 - (q_1^\pm)^2\right),
\label{eq:L_pm}
\end{align}
with $k_\pm$ denoting the Fermi wave vector of the two spin-split subbands at $q_1=q^\pm_1$. Consequently, a finite injection conductivity requires both $M_\perp \neq 0$ and $M_\parallel \neq 0$. When $M_\perp = 0$, the anticrossing gap closes, rendering the eigenstates $\mathbf{q}$-independent with vanishing quantum geometry and yielding $\sigma^{a;bc}_{\mathrm{inj}} = 0$. When $M_\parallel = 0$ ($q_0 = 0$), the two resonant lines sit symmetrically at $q_1^\pm = \pm\Delta q_\omega$, giving $\mathcal{L}_+ = \mathcal{L}_-$ and $\sigma^{a;bc}_{\mathrm{inj}} = 0$. Fig~\ref{angle_plot} illustrates the dependence of  $\sigma^{a;bc}_{\mathrm{inj}}$ on the in-plane magnetization angle $\phi_M$. Because generating a finite photocurrent requires both $M_\perp\propto \sin(\phi_M+\pi/4)\neq 0$ and $M_\parallel \propto \cos(\phi_M+\pi/4)\neq 0$, the conductivity vanishes all four diagonal crystal axes at $\phi_M=\pi/4,3\pi/4,5\pi/4$, and $7\pi/4$. This fourfold angular periodicity contrasts sharply with the pure Rashba and pure Dresselhaus limits, where rotational isotropy of the spin-orbit dispersion produces a twofold angular dependence with only two zero crossing per full field rotation.

\begin{figure}
\includegraphics[scale=.28]{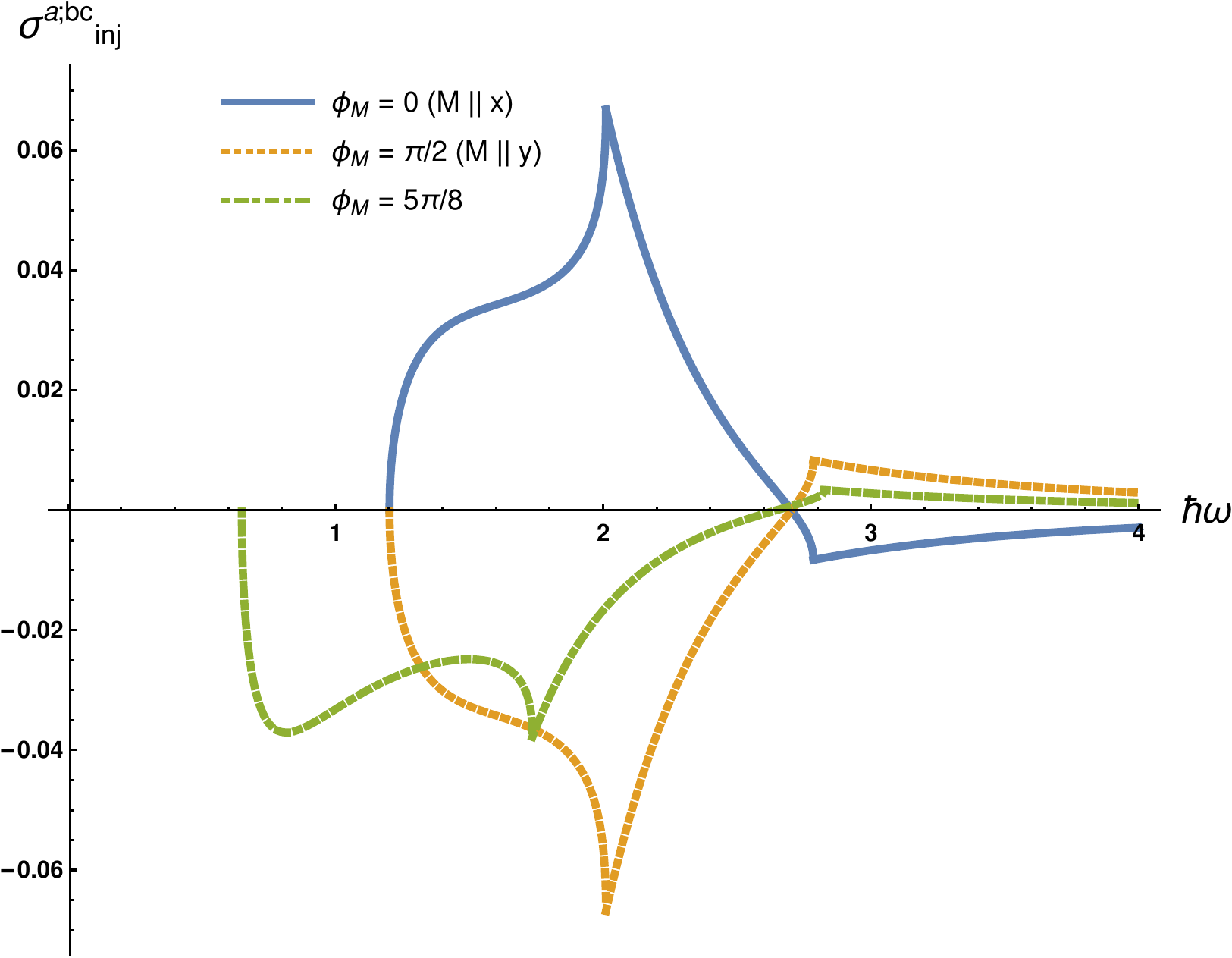}
\caption{Plot of $\sigma^{a;,bc}_{inj}$ with photon frequency $\hbar \omega$. The conductivity is expressed in unit of $\sigma_0=\frac{e^3\tau}{\pi \hbar^2 k_0}$.  Here $\lambda=1.0 \epsilon_0/k_0$, $\mu=1.5\epsilon_0$ and $M_0=.85 \epsilon_0$.}
\label{PSH_angle_plot}
\end{figure}

When both components ($M_\perp$ and $M_\parallel$) are nonzero, the frequency dependence of $\sigma^{a;bc}_{\mathrm{inj}}(\omega)$ is governed by two competing factors: a geometric phase-space asymmetry $(\mathcal{L}_+ - \mathcal{L}_-)$ and a rapid $\omega^{-4}$ dynamical decay. Because the group-velocity difference $\Delta v_{+-}^x$ changes sign across the anticrossing line $q_1 = q_0$, carriers excited along $q_1^+$ and $q_1^-$ inject counterpropagating photocurrents. Shifting $q_0$ off the Fermi-surface center forces $q_1^\pm = q_0 \pm \Delta q_\omega$ to sample unequal chords across the Pauli-allowed annulus $k_- < |\mathbf{q}| < k_+$. For $q_0 > 0$ and $\omega < \omega_c$, both lines intersect the inner Fermi circle ($|q_1^\pm| < k_-$), where the outer line slices the annulus more tangentially ($\mathcal{L}_+ > \mathcal{L}_-$, so $\sigma^{a;bc}_{\mathrm{inj}} < 0$). As $\omega$ increases, $q_1^+$ exits the inner Fermi circle ($|q_1^+| > k_- > |q_1^-|$), reducing $\mathcal{L}_+$ below $\mathcal{L}_-$ and reversing the net current sign across the crossover frequency $\omega_c$ defined by $\mathcal{L}_+(\omega_c) = \mathcal{L}_-(\omega_c)$. Simultaneously, the $\omega^{-4}$ decay reflects the localization of quantum geometry near $q_1 = q_0$: at high frequencies, the interband Berry connection scales as $|r_{+-}^x| \propto M_\perp/d(q_1)^2 \propto \omega^{-2}$, whereas both the joint density of states ($\propto \omega/\Delta q_\omega$) and $\Delta v_{+-}^x \propto \Delta q_\omega/d(q_1)$ saturate to $\mathcal{O}(1)$ constants, yielding an overall $|r_{+-}^x|^2 \propto \omega^{-4}$ suppression as transitions move away from the avoided crossing as shown in Fig~\ref{PSH_angle_plot}.

\textit{\color{blue}Circular Injection Conductivity:} Whereas the real part of $\sigma^{a;bc}_{\mathrm{inj}}$ governs linear magnetic injection currents driven by the quantum metric, its imaginary part $\mathrm{Im}[\sigma^{a;bc}_{\mathrm{inj}}]$ controls helicity-dependent circular injection currents governed by the interband Berry curvature $\Omega^{bc}_{+-}=-2\mathrm{Im}[r^b_{+-}r^c_{-+}]$ (antisymmetric under $b \leftrightarrow c$). For pure Rashba coupling under in-plane magnetic field the spin texture confined to the $xy$ plane, rendering $r^a_{+-}$ purely real and $\Omega^{bc}_{+-}=0$, so $\mathrm{Im}[\sigma^{a;bc}_\mathrm{inj}]=0$. Introducing out-of-plane Zeeman term $M_z\sigma_z$ tilts the spin texture out of the plane, generating a finite Berry curvature $\Omega^{xy}_{+-}\propto M_z$ and activating a non-zero circular injection response. Remarkably, in the persistent spin helix regime, $\mathrm{Im}[\sigma^{a;bc}_{\mathrm{inj}}]$ vanishes identically even for $M_z\neq 0$; because the uniaxial spin-orbit field locks $r^x_{+-}=r^{y}_{+-}$, the $1$D spin texture along $q_1$ has zero $2$D Berry curvature $\Omega^{xy}_{+-}=0$. (for details see the Ref.\cite{supply}).

\textit{\color{blue}{Linear Shift Conductivity}}: For pure Rashba coupling under an in-plane magnetic field, the normalized eigenstates take the form $\ket{\pm}=(\begin{pmatrix} 1 & \mp i e^{i\theta}\end{pmatrix})^T/\sqrt{2}$. Because the spin texture is confined strictly to the $xy$-plane (the equator of Bloch sphere), both band share the identical Berry connection $r^c_{++}=r^c_{--}=-\frac{1}{2}\partial_{k_c}\theta$, so their difference vanishes ($r^c_{++}-r^c_{--}=0$). Moreover, the interband Berry connection components $r^x{+-}=-\frac{\sin \theta}{2q}$ and $r^y_{+-}=\frac{\cos \theta}{2q}$, are purely real everywhere in momentum space, giving $\mathrm{arg} (r^a_{+-})\in {0,\pi}$ with zero momentum gradient. Consequently, the shift vector $R^{c,a}_{+-}=-\partial_{k_c}\mathrm{arg}(r^a_{+-}+(r^c_{++}-r^c_{--}))$ vanishes identically throughout the moemntum space, forcing the entire linear shift conductivity tensor ($\mathrm{Re} [\sigma^{c;ab}_{\mathrm{shift}}]$) to be identically zero. In the persistent spin helix regime under an in-plane magnetic field, all shift currents (both linear and circular) likewise vanish identically: the planar spin texture enforces $R^{c;a}_{+-}=0$ (supressing linear shift), while the uniaxial spin-orbit field locks $r^x_{+-}=r^{y}_{+-}$ so that $\Omega^{ab}_{+-}=0$ (supressing circular shift), thereby isolating a purely background free magnetic injection current. 

When an out-of-plane Zeeman component $M_z\neq 0$ is introduced, the linear shift conductivity in the PSH regime becomes finite for $\hbar \omega>2\sqrt{M^2_\perp+M^2_z}$ and is given by\cite{supply},
\begin{eqnarray}
\mathrm{Re}\sigma^{a;bc}_{\mathrm{shift}}&=&\frac{4e^3\lambda^2M_\perp M_z}{\pi \hbar^5\omega^2\Delta q_\omega(\hbar^2\omega^2-4M^2_z)}\nonumber\\&&\times(\mathcal{L}_+(\omega)+\mathcal{L}_-(\omega))
\label{linear-shift-PSH}
\end{eqnarray}
whereas the circular shift conductivity remains identically zero, $\mathrm{Im}\sigma^{a;bc}_{\mathrm{shift}}(\omega)=0$, because $r^x_{+-}=r^y{-+}$ still enforces $\Omega^{bc}_{+-}=0$. Notably, because $(\mathcal{L}_+(\omega)+\mathcal{L}_-(\omega))\geq 0$ and the optical resonance condition $\hbar \omega >2\sqrt{M^2_\perp+M^2_z}> 2M_z$ guarantees $\hbar^2\omega^2-4M^2_z>0$, the prefactor retains a fixed sign across all active frequencies. This is in sharp cotrast to the frequency-driven sign reversal of the magnetic injection current. This is due to the fact that the shift vector $R^{a;b}_{+-}(q_1)$ is even in $(q_1-q_0)$, so both the resonant line $q^\pm_{1}$ displace charge in the same direction ($\propto \mathcal{L}_++\mathcal{L}_-\geq 0$) and lock $\mathrm{Re}\!\left[\sigma^{c;ab}_{\mathrm{shift}}(\omega)\right]$ to a single fixed polarity. Conversely, the group velocity difference $\Delta v^x_{+-}$ is odd in $(q_1-q_0)$ which cause counterpropagating transitions to compete via $\mathcal{L}_+-\mathcal{L}_-$ and invert the current at $\omega_c$.

\begin{table*}[t]
\caption{\label{tab:selection_rules}Symmetry selection rules for second-order injection ($\sigma_{\mathrm{inj}}$) and shift ($\sigma_{\mathrm{shift}}$) conductivities in two-dimensional Rashba--Dresselhaus electron gases under purely in-plane ($\mathbf{M}_\parallel \neq 0, M_z = 0$), purely out-of-plane ($\mathbf{M}_\parallel = 0, M_z \neq 0$), and tilted 3D ($\mathbf{M}_\parallel \neq 0, M_z \neq 0$) magnetic fields. Here $\alpha$ and $\beta$ denote the Rashba and linear Dresselhaus coupling strengths, respectively, with $\alpha = \beta$ defining the persistent spin helix (PSH) regime (see also Ref\cite{supply}).}
\begin{ruledtabular}
\begin{tabular}{lccc}
Photocurrent channel & \begin{tabular}[t]{@{}c@{}}Purely in-plane \\ ($\mathbf{M}_\parallel \neq 0,\, M_z = 0$)\end{tabular} & \begin{tabular}[t]{@{}c@{}}Purely out-of-plane \\ ($\mathbf{M}_\parallel = 0,\, M_z \neq 0$)\end{tabular} & \begin{tabular}[t]{@{}c@{}}Tilted 3D field \\ ($\mathbf{M}_\parallel \neq 0,\, M_z \neq 0$)\end{tabular} \\[14pt]
\colrule
Linear injection ($\mathrm{Re}\,\sigma^{cab}_{\mathrm{inj}}$) & Nonzero ($\forall\,\alpha, \beta$) & $0$ & Nonzero ($\forall\,\alpha, \beta$) \\[4pt]
Linear shift ($\mathrm{Re}\,\sigma^{cab}_{\mathrm{shift}}$) & $0$ ($\forall\,\alpha, \beta$) & $0$ & \begin{tabular}[t]{@{}c@{}}$0$ for longitudinal Rashba ($R^{a,a}_{+-}=0$); \\ nonzero for $a \neq b$, $\alpha \neq \beta$, and PSH ($\propto M_\perp M_z$)\end{tabular} \\[14pt]
Circular injection ($\mathrm{Im}\,\sigma^{cxy}_{\mathrm{inj}}$) & $0$ ($\forall\,\alpha, \beta$) & $0$ & \begin{tabular}[t]{@{}c@{}}Nonzero for $\alpha^2 \neq \beta^2$ ($\propto M_z$); \\ $0$ at PSH ($\alpha = \beta$)\end{tabular} \\[14pt]
Circular shift ($\mathrm{Im}\,\sigma^{cxy}_{\mathrm{shift}}$) & \begin{tabular}[t]{@{}c@{}}Nonzero for $\alpha^2 \neq \beta^2$; \\ $0$ at PSH ($\alpha = \beta$)\end{tabular} & $0$ & \begin{tabular}[t]{@{}c@{}}Nonzero for $\alpha^2 \neq \beta^2$; \\ $0$ at PSH ($\alpha = \beta$)\end{tabular} \\
\end{tabular}
\end{ruledtabular}
\end{table*}

\begin{figure}
\includegraphics[scale=.3]{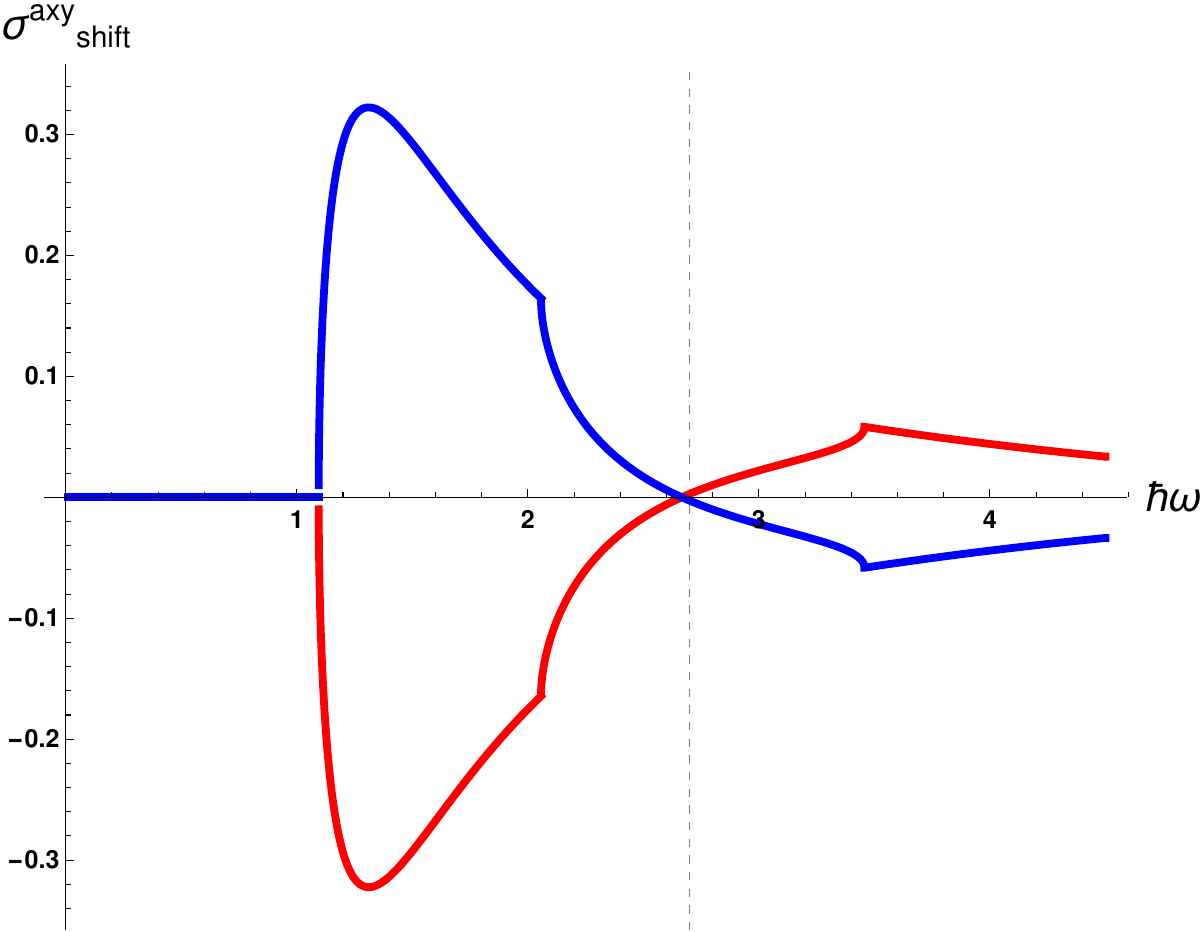}
\caption{Circular shift conductivity $\sigma^{a;xy}_{\mathrm{shift}}$ (with $a=x,y$ shown with blue (red) solid line) for pure rashba coupling. The dotted vertical line corresponds to the frequency $\omega_c$ where the conductivity flip sign.}
\label{circular_rashba}
\end{figure}

\textit{\color{blue}Circular Shift Conductivity:} For pure Rashba coupling under in-plane magnetic field ($M_z=0$), we obtain the finite circular shift conductivity components\cite{supply}
\begin{eqnarray}
\mathrm{Im}\sigma^{xxy}_{\mathrm{shift}}&=&\frac{e^3\alpha}{2\pi\hbar^4\omega^2}\cos\phi_M(s_+-s_-)\\
\mathrm{Im}\sigma^{yxy}_{\mathrm{shift}}&=&\frac{e^3\alpha}{2\pi\hbar^4\omega^2}\sin\phi_M(s_+-s_-)
\end{eqnarray}
indicating that the resulting circular shift current $J^{\mathrm{circ},\mathrm{shift}}$ follows strictly parallel to the in-plane magnetic field orientation $\phi_M$. Because the circular injection conductivity vanishes identically when $M_z=0$ ($\mathrm{Im}\sigma^{a;bc}_\mathrm{inj}=0$), this signal represents a pure shift photocurrent completely free from circular injection interference. Moreover, the geometric factor $(s_+-s_-)$ drives a frequency-induced sign-reversal across the critical frequency $\omega_c \propto \sqrt{\mu-E_0}$ as shown in Fig~\ref{circular_rashba}. The generalized expression for both linear and circular shift conductivity in the presence of an out-of-plane field $M_z\neq 0$ is provided in the Supplemental Material \cite{supply}.

All the results for pure rashba coupling remains intact for pure Dresselhaus coupling also. The unitary spin rotation $U=(\sigma_x+\sigma_y)/\sqrt{2}$ maps the pure Rashba Hamiltonian onto the pure Dresselhaus limit ($\alpha \rightarrow \beta$) under $(M_x,M_y,M_z)\rightarrow (M_y,M_x,-M_z)$. Thus the all closed-form conductivity expressions, selection rules, and the $\omega_c \propto \sqrt{\mu-E_0}$ sign reversal carry over directly to the pure Dresselhaus regime upon replacing $\phi_M\rightarrow \pi/2-\phi_M$ and $M_z \rightarrow -M_z$. The selection rules of conductivities for different parameter regime are summarized in table~\ref{tab:selection_rules}.

\textit{\color{blue}Experimental feasibiity and material exstimates:} To assess the experimental observability of the frequency-induced photocurrent reversal, we evaluate our analytical expression using realistic parameters for gate-tunable semiconductor quantum wells and oxide interface. In an InAs-based two-dimensional electron gas ($m^*\approx 0.023 m_e$, $\alpha \approx 20 \mathrm{meV.nm}$ and effective $g$-factor $|g^*|\approx 15$\cite{Irie-APE19, Koralek-Nat09}) subjected to an in-plane magnetic field $B_\parallel=2 \mathrm{T} (|M|=\sqrt{M^2_x+M^2_y}\approx 0.87 \mathrm{meV})$, the Zeeman-shifted Dirac point sits at $E_0=\frac{\hbar^2M^2}{2m^*\alpha^2}\approx 3\mathrm{meV}$. At typical chemical potential $\mu=10 \mathrm{meV} (\mu > E_0)$, the critical sign-reversal frequency lies at $\hbar \omega_c=2\alpha\sqrt{2m^*(\mu-E_0)}/\hbar \approx 2.6 \mathrm{meV} (\nu_c=\omega_c/2\pi \approx 0.7 \mathrm{THz})$, well within the spectral range of standard terahertz source. For a momentum relaxation time $\tau=1 \mathrm{ps}$, the peack magnetic injection conductivity reaches $\mathrm{Re}\sigma^{xxx}_\mathrm{inj}\sim 8.942 \times 10^{-10} \mathrm{A.m/V^2}$ (corresponding to a injection current $\approx 67.4 \mathrm{\mu A}$ with laser intesity $10^7 W/m^2$). Similarly, at LaAIO$_3$/SrTiO$_3$ (001) interfaces ($m^*\approx 0.7 m_e$, $\alpha \approx 3 \mathrm{meV. nm}$, $g^*\approx 2$) under $B_\parallel=5 T$, $\omega_c$ falls in the $0.5-2 \mathrm{THz}$ window and is continously tunable via back-gate voltage across $\mu=E_0$ Lifshitz transition.

\textit{\color{blue} Robustness against thermal smearing and disorder:} Our closed-form condutivities expression are derived at $T=0$ in the clean limit and the sign reversal at $\omega_c$ is protected by the Pauli-blocking arc rather than fine tuned van Hove singularities. Incorporating finite temperature via Fermi-Dirac distribution $f(E,T)$ and quasiparticle broadening $\eta=\hbar/\tau$ via Lorentzian replacement of resonant condition $\delta(\Delta E-\hbar \omega)$ rounds off the sharp thresold edges $\omega_\mathrm{min}$ and $\omega_\mathrm{max}$ but leave the zero crossing (and hence sign reversal) at $\omega_c$ intact as long as $k_BT ,\hbar/\tau \ll \hbar(\omega_\mathrm{max}-\omega_\mathrm{min})$. Furthermore, because all linear shift conducutivity ($\mathrm{Re}\sigma^{cab}_{\mathrm{shift}}$) vanish identically across the entire Rashba-Dresselhaus parameter space for in-plane magnetic fields, the linealry polarized dc photocurrent remains free from competing $\tau$-independent shift backgrounds even in moderately disordered samples. Conversely, for circular polarized light, all circular injection conductivity components ($\mathrm{Im}\sigma^{cxy}_{\mathrm{inj}}$) vanish identically due to the coplanar spin texture, isolating a pure, $\tau$-independent circular shift response across the entire Rashba-Dresselhaus parameter space (which itself vanishes at the persistent spin helix point $\alpha=\beta$). At low excitation frequencies ($\omega \tau \leq 1$), intraband semiclassical ratched and Berry-curvature dipole contributions can coexist; however, operating in the interband resonant regime ($\hbar \omega > \hbar \omega_\mathrm{min}$) cleanly isolates the interband magnetic photovoltaic response.

\textit{\color{blue}Conclusions:} In summary, we have developed an exact analytical theory of second-order bulk photovoltaic responses in magnetized Rashba-Dresselhaus two-dimensional electron gases. We demonstrated that the interplay between parabolic kinetic energy and Zeeman-shifted spin-orbit bands restricts interband optical transitions to asymmetric Pauli-blocked arccs, driving a universal frequency-induced sign reversal of the dc photocurrent above a critical chemical potential $\mu>E_0$. In the pure Rashba/Dresselhaus limit, the sign reversal frequency follows an exact isotropic scaling $\hbar \omega_c=2\alpha\sqrt{2m(\mu-E_0)}/\hbar$ that vanishes continously at the Lifshitz transition $\mu=E_0$, whereas at the persistent spin helix point $(\alpha=\beta)$, parallel line resonance geometry transforms $\omega_c$ into a field-angle-dependent thresold bounded by the anticrossing gap. Crucially, coplanar spin-momentum locking enforces a background-free linear injection regime across all Rashba-Dresselhaus ratios under lineraly polarized light, while circularly polarized light isolates pure circular shift current that vanish identically at $\alpha=\beta$ along side a twofold-to-fourfold transformation of the in-plane magneto-photocurrent anisotropy. Our result establish a versatile, all-optical route to reverse dc photocurrent without flipping magnetic fields or light helicity and provide sharp spectroscopic diagnostics of Fermi-surface topology and persistent spin helix symmetry in quantum wells and oxide heterostructures. Finally,  extending this framework to systems with higher-order $k^3$ spin-orbit interactions—such as heavy-hole quantum wells and SrTiO$_3$ based interface~\cite{Moriya-PRL14,Naka-PRL12,Sinha-PRB25,Hsiu-PRB25} offers an exciting direction for future exploration.

\textit{Acknowledgments:} I gratefully acknowledge the financial support provided by Ramakrishna Mission Vidyamandira for this work. 

\textit{Data Availability:} The data are available from the authors upon reasonable request.

\end{document}